\documentclass[aps,prl,reprint,superscriptaddress,nofootinbib]{revtex4-2}

\usepackage[latin9]{inputenc}
\usepackage{color}
\usepackage{verbatim}
\usepackage{amsmath}
\usepackage{amssymb}
\usepackage{dsfont}
\usepackage{graphicx}
\usepackage{esint}
\usepackage{esvect}
\usepackage{braket}
\usepackage{amsmath,bm}
\usepackage{makecell}
\usepackage{graphicx}
\usepackage{pifont}

\usepackage{subfigure}
\usepackage{url}
\usepackage{lipsum}
\usepackage[dvipsnames]{xcolor}
\usepackage[
    colorlinks,
    linkcolor={blue!80!black},
    citecolor={blue!80!black},
    urlcolor={blue!80!black}
]{hyperref}

\usepackage{gensymb}
\usepackage{xfrac}
\usepackage{float}

\makeatletter
\@ifundefined{textcolor}{}
{%
 \definecolor{BLACK}{gray}{0}
 \definecolor{WHITE}{gray}{1}
 \definecolor{RED}{rgb}{1,0,0}
 \definecolor{GREEN}{rgb}{0,1,0}
 \definecolor{BLUE}{rgb}{0,0,1}
 \definecolor{CYAN}{cmyk}{1,0,0,0}
 \definecolor{MAGENTA}{cmyk}{0,1,0,0}
 \definecolor{YELLOW}{cmyk}{0,0,1,0}
}

\usepackage{soul}
\usepackage{ulem}

\draft
\makeatother
\begin{document}
\begingroup
  \renewcommand{\thefootnote}{*}
  \footnotetext{These authors contributed equally to this work.}
  \renewcommand{\thefootnote}{\ensuremath{\dagger}}
  \footnotetext[2]{Correspondence: jaafar@pks.mpg.de and lsmejkal@pks.mpg.de.}
\endgroup

\title{Surface $p$-wave magnetism in Mn$_5$Si$_3$}

\author{Jaafar N.\ Ansari\textsuperscript{*\ensuremath{\dagger}}}
\affiliation{Max Planck Institute for the Physics of Complex Systems, N\"othnitzer Str. 38, 01187 Dresden, Germany}
\author{Taikang Chen\textsuperscript{*}}
\affiliation{Max Planck Institute for the Physics of Complex Systems, N\"othnitzer Str. 38, 01187 Dresden, Germany}
\author{Clara K. Geschner\textsuperscript{*}}
\affiliation{Max Planck Institute for the Physics of Complex Systems, N\"othnitzer Str. 38, 01187 Dresden, Germany}
\author{Jan Priessnitz}
\affiliation{Max Planck Institute for the Physics of Complex Systems, N\"othnitzer Str. 38, 01187 Dresden, Germany}
\author{Rodrigo Jaeschke-Ubiergo}
\affiliation{Institute of Physics, Johannes Gutenberg University Mainz, 55099 Mainz, Germany}
\author{Colin Lange}
\affiliation{Institute of Physics, Johannes Gutenberg University Mainz, 55099 Mainz, Germany}
\author{Anna Birk Hellenes}
\affiliation{Institute of Physics, Czech Academy of Sciences, Cukrovarnick\'a 10, 162 00 Praha 6, Czech Republic}
\affiliation{Institute of Physics, Johannes Gutenberg University Mainz, 55099 Mainz, Germany}
\author{Johannes Mitscherling}
\affiliation{Max Planck Institute for the Physics of Complex Systems, N\"othnitzer Str. 38, 01187 Dresden, Germany}
\affiliation{Institute for Theoretical Physics and Astrophysics, University of W\"urzburg, D-97074 W\"urzburg, Germany}
\affiliation{W\"urzburg-Dresden Cluster of Excellence ctd.qmat, D-97074 W\"urzburg, Germany}
\author{Jairo Sinova}
\affiliation{Institute of Physics, Johannes Gutenberg University Mainz, 55099 Mainz, Germany}
\affiliation{Department of Physics, Texas A\&M University, College Station, Texas 77843-4242, USA}
\author{Rafael Gonzalez-Hernandez}
\affiliation{Max Planck Institute for the Physics of Complex Systems, N\"othnitzer Str. 38, 01187 Dresden, Germany}
\affiliation{Departamento de F\'isica y Geociencias, Universidad del Norte, Barranquilla, Colombia}
\author{Libor \v Smejkal\textsuperscript{\ensuremath{\dagger}}}
\affiliation{Max Planck Institute for the Physics of Complex Systems, N\"othnitzer Str. 38, 01187 Dresden, Germany}
\affiliation{Max Planck Institute for Chemical Physics of Solids, N\"othnitzer Str. 40, 01187 Dresden, Germany}
\affiliation{Institute of Physics, Czech Academy of Sciences, Cukrovarnick\'a 10, 162 00 Praha 6, Czech Republic}

\date{\today}

\begin{abstract}
Antiferromagnets with parity-time-reversal ($\mathcal{PT}$) symmetry constitute an abundant class of magnetic materials. However, $\mathcal{PT}$ symmetry enforces Kramers spin degeneracy, seemingly precluding unconventional spin-splitting phenomena.
This limitation was recently addressed through the prediction of altermagnetic surface states on collinear antiferromagnets, featuring broken time-reversal symmetry and even-parity $d$-, $g$-, and $i$-wave spin polarization.
Here, we predict a distinct class of surface states in noncollinear antiferromagnets, characterized by preserved time-reversal symmetry and odd-parity $p$-wave spin polarization. Combining spin-group theory with first-principles calculations, we demonstrate this phenomenon on the (001) surface of the antiferromagnet Mn$_5$Si$_3$. We construct a slab geometry in which Kramers degeneracy is lifted at the surface while the combined time-reversal-translation ($\mathcal{T}t$) symmetry is preserved, giving rise to $p$-wave surface magnetism.
As an experimentally accessible signature of this phenomenon, we predict a large nonrelativistic surface Edelstein effect, which can be readily detected using magneto-optical techniques.

\end{abstract}

\maketitle

Unconventional magnets such as altermagnets exhibit compensated net magnetization yet large nonrelativistic spin splitting~\cite{jungwirth_symmetry_2026}. The discovery of altermagnets has introduced a new paradigm in spintronics, combining the zero stray fields and ultrafast dynamics of antiferromagnets with strong spin-polarized transport typical of ferromagnets \cite{smejkal2020,smejkal2022beyond,smejkal2022emerging}.  Altermagnets exhibit time-reversal-symmetry-breaking even-parity $d$-, $g$-, or $i$-wave spin splitting in momentum space. In contrast, the more recently uncovered odd-parity-wave magnets, also called antialtermagnets~\cite{jungwirth_altermagnetism_2025}, host time-reversal-symmetric odd-parity $p$-, $f$-, or $h$-wave spin splitting~\cite{hellenes2024pwave,cheng2026evidence,mitscherling_microscopic_2026}. 
Odd-parity-wave magnets exhibit characteristic time-reversal-symmetric signatures such as the nonrelativistic Edelstein effect~\cite{edelstein1990spin, pari2025nonrelativistic, chakraborty2025highly} and nonlinear optical and photocurrent responses~\cite{sivianes2025optical, xu2021light, trama2025nonlinear}, while linear anomalous Hall response is forbidden by symmetry.

\begin{figure*}[htbp]
    \centering
    \includegraphics[width=0.8\textwidth]{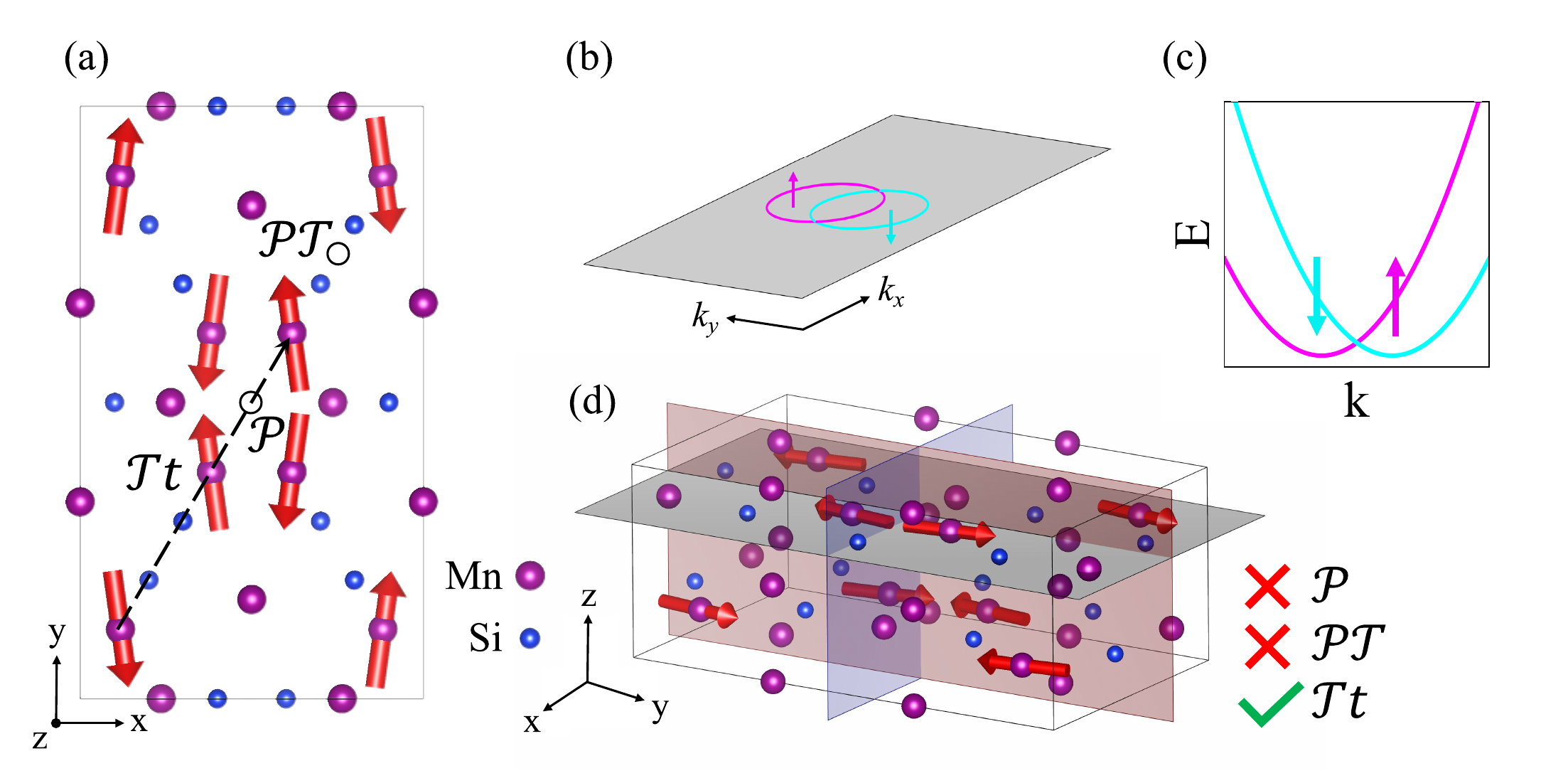}
    \caption{
        Symmetry-breaking mechanism for surface $p$-wave spin-splitting
        in Mn$_5$Si$_3$.
        (a) Top view of the bulk crystal and coplanar magnetic structure (Mn in purple, Si in blue and magnetic moments as red arrows).
        In this phase, Kramers spin degeneracy is enforced by the combined parity-time-reversal symmetry $\mathcal{P}\mathcal{T} = \{\mathcal{P}|\sfrac{1}{2},\sfrac{1}{2}, 0\}'$.
       (b) Schematic Fermi surface and (c) electronic band dispersion $E(k)$ illustrating characteristic $p$-wave spin-splitting upon breaking the $\mathcal{PT}$ symmetry. Magenta and cyan colors represent spin-up and spin-down polarization, respectively.  
       (d) Cleavage along the (001) plane, which breaks $ \mathcal{PT} $ symmetry.
       On the cleaved surface (grey horizontal plane), both $ \mathcal{P} $ and $ \mathcal{PT}$ symmetries are broken, while 
       combined time-reversal and lattice translation symmetry $\mathcal{T}t$ is preserved. Specifically, (001) mirror symmetry (grey) and (100) vertical glide plane symmetry (red) are broken, while (010) mirror symmetry (blue) is preserved. The (010) mirror symmetry enforces the $k_y = 0$ spin-degenerate nodal line, characteristic of $p$-wave magnetism.
       }
    \label{fig:struct}
\end{figure*}

While there are hundreds of predicted material candidates for altermagnetism and antialtermagnetism~\cite{bai_altermagnetism_2024, hellenes2024pwave}, only a few have hitherto been experimentally verified in the bulk,
including archetypal altermagnets MnTe~\cite{brekke2024minimal, Krempasky2024altermagnetic, lee2024broken, osumi2024observation, hajlaoui2024temperature, chilcote2024stoichiometry, amin2024nanoscale, liu2024chiral} and
CrSb~\cite{reimers2024direct, yang2025three, ding2024large, zeng2024observation, Li2025, thadathil2026fermi,long20263d}. 
For antialtermagnets, direct photoemission evidence of p-wave magnetism has been reported in
EuSi \cite{cheng2026evidence}. $p$-wave spin-polarization has been experimentally indirectly indicated also in the spin-spiral multiferroic
NiI$_2$ \cite{Song2025}, 
and in the metallic helimagnet Gd$_3$(Ru$_{1-\delta}$Rh$_{\delta}$)$_4$Al$_{12}$ \cite{Yamada2025}, where the $p$-wave states are influenced by incommensurability or weak ferromagnetic modulation.
The compensated magnet Mn$_5$Si$_3$ has been identified as another particularly
promising material candidate, as it can exhibit several types of magnetic phases.
Bulk Mn$_5$Si$_3$ has a high-temperature antiferromagnetic phase \cite{gottschilch2012,Srgers2024} and transitions to an odd-parity-wave magnet at low temperatures~\cite{gottschilch2012,hellenes2024pwave,sivianes2025optical}. This contrasts with the altermagnetic behavior reported in thin films of Mn$_5$Si$_3$,
evidenced by a large anomalous Hall effect \cite{Reichlova2024}, anomalous Nernst response \cite{Badura2025}, and time-reversal-symmetry-breaking spin injection \cite{Mencos2026}.
This strong sensitivity of various types of spontaneous symmetry breaking on external parameters makes the material an ideal candidate to study boundary-driven magnetic responses.

At the same time, the vast majority of known compensated magnets crystallize with combined space-time inversion ($\mathcal{PT}$) symmetry, which enforces global Kramers degeneracy across the entire Brillouin zone~\cite{smejkal_electric_2017, tang_dirac_2016} and strictly forbids nonrelativistic spin splitting in the bulk.
Recently, surface-induced $\mathcal{PT}$-symmetry breaking was shown to generate emergent $d$-, $g$-, and $i$-wave altermagnetism at the surfaces of bulk $\mathcal{PT}$-symmetric antiferromagnets~\cite{mazin_induced_2023,lange2026emergent,jaeschkeubiergo2026emergence,Wang2026}. This raises a natural question of whether an analogous mechanism can be devised to generate antialtermagnetic, odd-parity-wave spin splittings. 

Here, we answer the question in the affirmative by demonstrating nonrelativistic surface $p$-wave magnetism in a bulk $\mathcal{PT}$-symmetric antiferromagnet. Using spin space group analysis and first-principles Wannier-based slab calculations for a $\mathcal{PT}$-symmetric, coplanar noncollinear antiferromagnetic order of  Mn$_5$Si$_3$, 
we show that termination at the (001) surface lifts bulk Kramers degeneracy and stabilizes spin-polarized surface states with linear-in-momentum spin splitting. Furthermore, we show that this surface $p$-wave magnetism generates a large nonrelativistic surface Edelstein effect, providing a direct electrical probe of boundary-induced odd-parity-wave magnetism.

{\it Principles of surface p-wave magnetism.} ---

We begin by introducing the symmetry mechanism underlying surface $p$-wave magnetism in conventional noncollinear $\mathcal{PT}$-symmetric antiferromagnets. The electrostatic potential associated with a surface can break inversion symmetry and, for suitable surface orientations, remove the $\mathcal{PT}$ symmetry protecting bulk Kramers degeneracy. As we demonstrate below, the resulting surface symmetry can permit nonrelativistic $p$-wave spin splitting.
In Fig.~\ref{fig:struct}, we illustrate this on a showcase system, the noncollinear phase of $\mathrm{Mn_5Si_3}$.
The system, shown in Fig.~\ref{fig:struct}(a), is a conventional $\mathcal{PT}$ antiferromagnet that also exhibits spatial inversion symmetry $\mathcal{P}$. The $\mathcal{PT}$ symmetry protects Kramers' spin degeneracy across the whole Brillouin zone. Applying an out-of-plane electric field generates a $p$-wave spin-polarized Fermi surface and spin splitting, as shown schematically in Fig.~\ref{fig:struct}(b,c).
The (001) surface, illustrated in Fig.~\ref{fig:struct}(d), breaks the $\mathcal{PT}$ and $\mathcal{P}$ symmetries, while it preserves the combined time-reversal and lattice translation symmetry $\mathcal{T}t$. Jointly with the symmetry of the coplanar noncollinear spin ordering, $\mathcal{T}t$ symmetry should, according to symmetry criteria~\cite{hellenes2024pwave}, lead to the nonrelativistic, exchange-driven $p$-wave spin splitting. We will now in detail analyze the symmetries and first-principles calculations for the $\mathrm{Mn_5Si_3}$ system.

{\it Bulk and slab crystal structures and symmetries} ---

Bulk $\mathrm{Mn_5Si_3}$ crystallizes in a hexagonal lattice with a nonmagnetic unit cell belonging to space group $P6_3/mcm$ (No.~193). The magnetic order breaks the six-fold rotation axis, lowering the symmetry of the unit cell to $Cmcm$ (No.~64).
In our calculations, we use the experimentally determined orthorhombic unit cell with lattice parameters $a = 6.8970\,\text{\AA}$, $b = 11.9085\,\text{\AA}$, and $c = 4.7967\,\text{\AA}$, published in the MAGNDATA database (\#1.88)~\cite{gottschilch2012}.
The magnetic order belongs to spin space group ${}^{2_z}C{}^{2_y}m_y{}^{2_y}c_x{}^{1}m_z{}^{m_z}1$. Here, the spin-translation operation $[C_{2z}{\parallel}E|\sfrac{1}{2}, \sfrac{1}{2}, 0]$ (represented by ${}^{2_z}C$) and the coplanar spin-only operation $[M_z {\parallel}E]$ give rise to $[\mathcal{P}{\parallel}E|\sfrac{1}{2}, \sfrac{1}{2}, 0]$ which acts here as time-reversal-translation symmetry $\mathcal{T}t$.
$\mathcal{T}t$ combined with inversion symmetry $\mathcal{P}$ forms $\mathcal{PT}$ symmetry which enforces spin-degenerate electron dispersion throughout the entire Brillouin zone. $\mathcal{PT}$ symmetry is unaffected by inclusion of spin-orbit coupling and forbids relativistic spin splitting as well -- the material has Type-IV magnetic space group $C_Pm'cm'$ (\#63.16.526).  Within the structure, Mn atoms are located in 3 different Wyckoff positions. Only Mn atoms in the $8g$ Wyckoff position have a measurable magnetic moment of $1.9~\mathrm{\mu_B}$, while the remaining Mn atoms in Wyckoff positions $8e$ and $4c$ have vanishingly small magnetic moments, even though the magnetic space group does not forbid them.

Upon cleavage along the (001) plane, the mirror $[E{\parallel}M_z]$ and the glide plane $[C_{2y}{\parallel}M_x|0,0,\sfrac{1}{2}]$ are broken. Importantly, both $\mathcal{P}$ and $\mathcal{PT}$ are broken as well and the surface symmetry is reduced to the spin space group ${}^{2_z}C^{2_{y}}m_y{}^{m_z}1$. Breaking $\mathcal{PT}$ lifts the bulk degeneracy, but since $\mathcal{T}t$ is preserved, the induced nonrelativistic surface spin-splitting is time-reversal-symmetric, $p$-wave, with a leading term in the momentum-dependent effective Hamiltonian $H_{\text{eff}}(\mathbf{k}) = C_1 k_y \sigma_z + \mathcal{O}(\mathbf{k}^3)$ and a nodal line at $k_y = 0$, where $\boldsymbol{k}$ denotes crystal momentum.

{\it $p$-wave magnetism at the surface.} ---

\begin{figure}[htbp]
    \centering
    \includegraphics[width=\columnwidth]{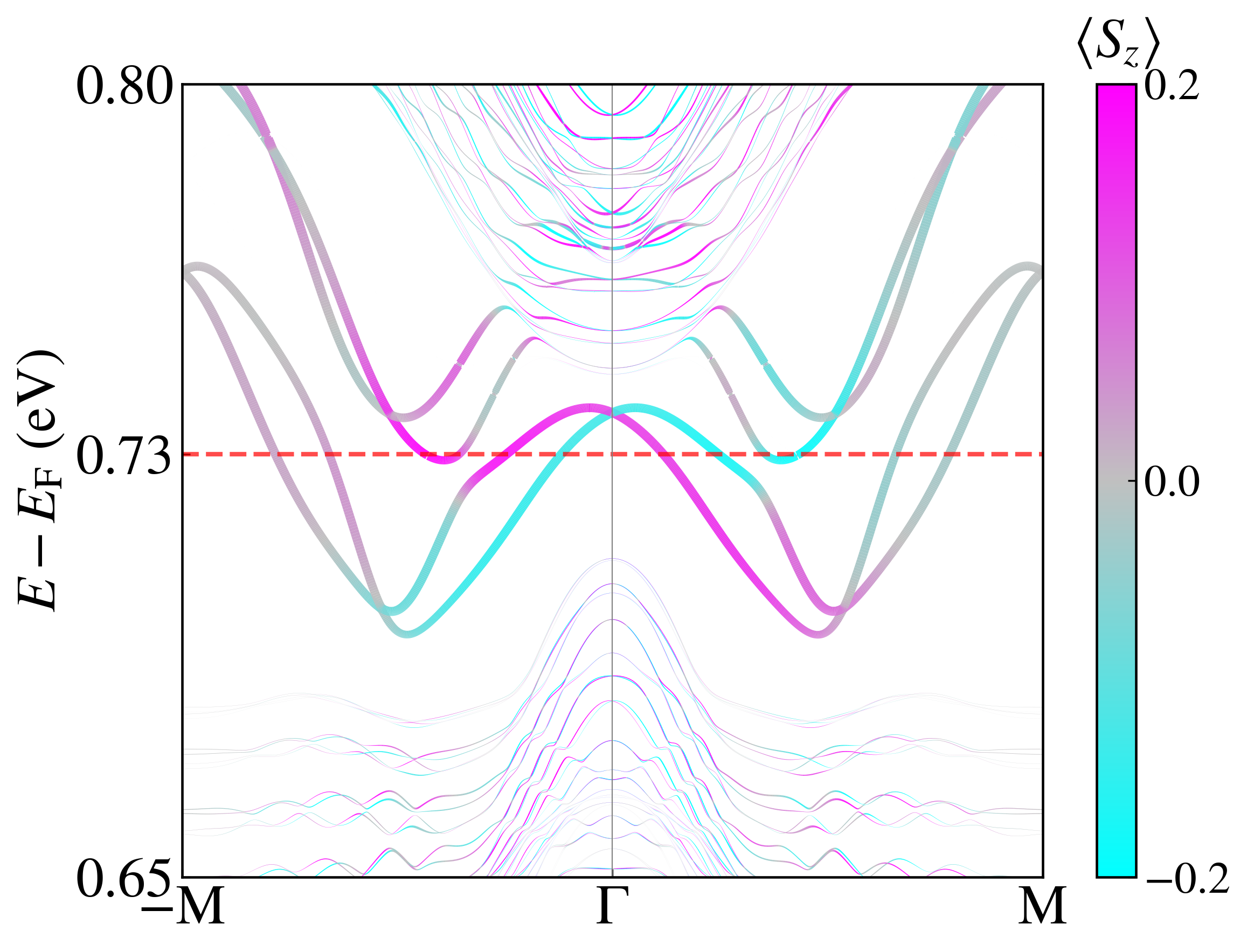}
    \caption{
        Surface-projected band structure of the (001) surface.
        Line thickness indicates bottom-surface-projected weight (Mn-terminated layer); color indicates out-of-plane spin-expectation value
        $ \left<S_z\right> $, demonstrating $p$-wave spin splitting around $ \Gamma $.
        The horizontal dashed line at $ E - E_\text{F} = 0.73\,{\text{eV}} $
        marks the iso-energy cut shown in Fig.~\ref{fig:fs_dos}.
        The high symmetry point is $\mathrm{M} = (\sfrac{1}{2},\sfrac{1}{2}, 0)$.
        }
    \label{fig:bs}
\end{figure}

We verify this symmetry-breaking mechanism in antiferromagnetic Mn$_5$Si$_3$ by constructing a 15-unit-cell slab terminated along the (001) plane using a Wannier tight-binding Hamiltonian derived from density functional theory (DFT).
The bulk antiferromagnetic structure is shown in Fig.~\ref{fig:struct}(a).
To eliminate hybridization between opposite surface boundaries, we constructed
the slab with distinct top (MnSi-terminated, shown in Fig.~\ref{fig:struct}(d)) and bottom (Mn-terminated) surfaces.
The spin-polarized electronic band structure along the $-M$ to $\Gamma$ to $M$ path, shown in Fig.~\ref{fig:bs}, is consistent with the presence of $p$-wave spin-splitting.
Distinct spin-split bands appear at $ \mu = 0.73\,\text{eV} $ above the Fermi level.
The line thickness of the bands is weighted by the bands' projection onto the bottom surface,
hence showing that these bands are overwhelmingly due to surface states, whereas the thin ones are from bulk states. Crucially, the spin polarization reverses sign across $ \Gamma $,
which satisfies $ S_z(-\mathbf{k}) = -S_z(\mathbf{k}) $, as required \cite{hellenes2024pwave}.

\begin{figure}[t]
    \centering
    \includegraphics[width=\columnwidth]{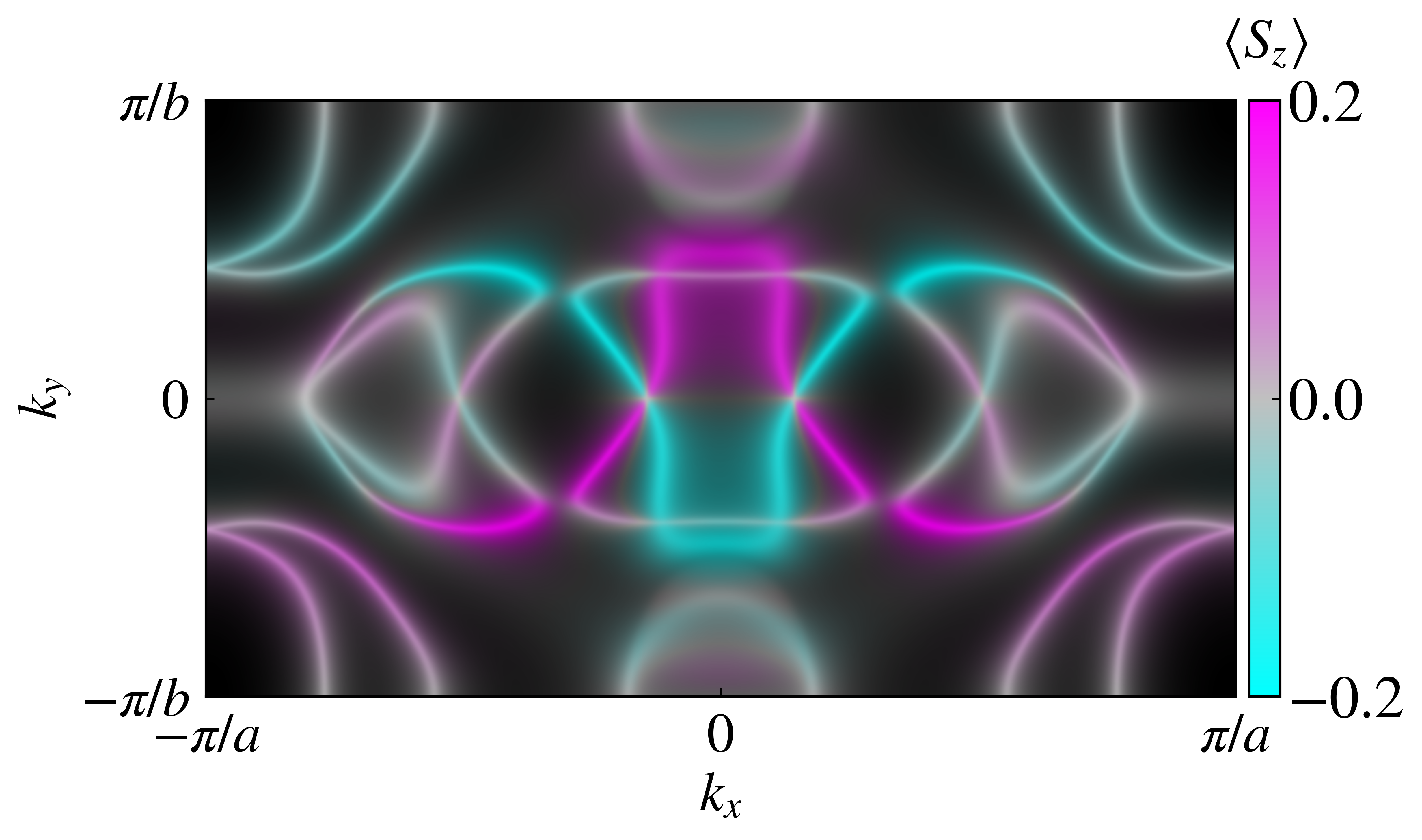}
    \caption{
        Spin-polarized constant-energy contour of the (001) surface
        at $ E - E_\text{F} = 0.73\,{\text{eV}} $, marked by the dashed red line
        in Fig.~\ref{fig:bs}.
        Color denotes out-of-plane spin-expectation value
        $ \left<S_z\right> $, which exhibits $p$-wave symmetry across $ k_y = 0 $. Color brightness against the black background represents the surface-projected density of states.
    }
    \label{fig:fs_dos}
\end{figure}

Furthermore, we calculated a constant-energy contour and spin polarization of the surface states in the 2D momentum space, as shown in Fig.~\ref{fig:fs_dos}.
Calculated at the $ \mu = 0.73\,\text{eV} $ chemical potential, the $p$-wave spin-splitting anisotropy
is immediately evidenced by a single nodal line at $k_y = 0$ and opposite spin polarization at opposite crystal momenta.
This characteristic spin-splitting is purely exchange-driven, since the spin-orbit coupling (SOC) is set to zero in our calculations.
The color brightness is determined by the surface-projected density of states, such that all visible features come from the surface states.
Both the band structure and constant-energy contour were calculated using a modified version of WannierTools \cite{WU2017}.

{\it Linear surface Edelstein effect.} ---

       \begin{figure*}[htbp]
        \centering
        \includegraphics[width=0.67\textwidth]{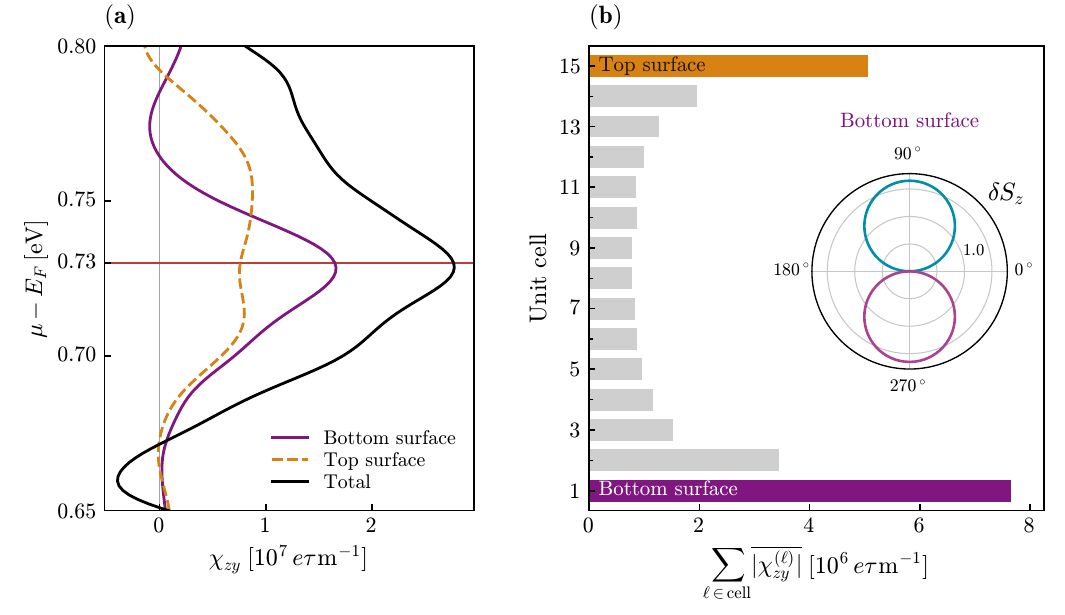}
        \caption{
         (a) Linear Edelstein susceptibility $\chi_{zy}$ of a
         15-unit-cell Mn$_5$Si$_3$ slab, calculated without spin--orbit coupling
         as a function of the chemical potential $\mu$. The top-surface
         (dashed orange) and bottom-surface (solid purple) contributions are
        shown alongside the total slab response (solid black). The horizontal
        line at $\mu-E_{\mathrm{F}}=0.73\,\mathrm{eV}$ marks the energy of the
         constant-energy cut in Fig.~\ref{fig:fs_dos}.
         (b) Layer-resolved susceptibility summed within each unit cell and
          averaged over $0.65 \leq (\mu-E_{\mathrm{F}})/\mathrm{eV} \leq 0.80$.
          The bottom, top, and central unit cells contribute
          $7.66$, $5.06$, and $0.78$, respectively, in units of
          $10^6\,e\tau\,\mathrm{m}^{-1}$.
          The inset shows the out-of-plane spin accumulation $\delta S_z$ at
          the bottom surface as a function of the in-plane electric-field
          direction at $\mu-E_{\mathrm{F}}=0.73\,\mathrm{eV}$.
        }
        \label{fig:surface_edelstein}
    \end{figure*}

Surface $p$-wave magnetism should enable a surface variant of the nonrelativistic linear Edelstein effect \cite{chakraborty2025highly}.
Fig.~\ref{fig:surface_edelstein} shows the calculated effect in a 15-unit-cell coplanar
$\mathrm{Mn}_5\mathrm{Si}_3(001)$ slab. In the absence of SOC, symmetry-allowed components of the Edelstein response tensor, having the generalized Jahn symbol \(aMV\)~\cite{etxebarria_crystal_2025}, are determined by the spin point group of the system. The tensor has a single allowed component, \(\chi_{zy}\),
which couples an in-plane electric field \(E_y\) to a spin accumulation
\(\delta S_z\) normal to the spin plane. With SOC, the relativistic
magnetic point group \(m1'\) allows four independent components of the
\(eV^2\) tensor. We discuss the relativistic response in the
Supplemental Material.

We evaluate the intraband response in the constant-relaxation-time
approximation \cite{chakraborty2025highly}. For a uniform mesh of \(N_k\) points in the two-dimensional
Brillouin zone, the contribution from atomic plane \(\ell\) is
\begin{equation}
\chi_{\alpha j}^{(\ell)}(\mu)
=
-\frac{e\tau}{A_{\parallel}N_k}
\sum_{n\mathbf{k}}
s_{n\ell}^{\alpha}(\mathbf{k})\,v_{nj}(\mathbf{k})\,
\left[
-\frac{\partial f_0(\varepsilon_{n\mathbf{k}}-\mu)}
       {\partial\varepsilon_{n\mathbf{k}}}
\right],
\label{eq:layer_linear_edelstein}
\end{equation}
where \(-e\) is the electron charge, \(\tau\) is the relaxation time,
\(A_{\parallel}\) is the in-plane unit-cell area, and \(v_{nj}\) is the
in-plane group velocity of the slab band. The area normalization gives
a sheet spin response, with spin measured in units of \(\hbar\).
The derivative of the Fermi--Dirac distribution \(f_0\) selects the
states near the chemical potential.

Following the layer-projection scheme introduced for
$\mathrm{KV}_2\mathrm{Se}_2\mathrm{O}$~\cite{jaeschkeubiergo2026emergence},
we define the spin expectation on plane \(\ell\) as
\begin{equation}
\begin{aligned}
P_\ell(\mathbf{k})
&= \sum_{a\in\ell}
|\phi_{a\mathbf{k}}\rangle\langle\phi_{a\mathbf{k}}|,\\
s_{n\ell}^{\alpha}(\mathbf{k})
&= \langle\psi_{n\mathbf{k}}|
P_\ell(\mathbf{k})
\left(\mathbf{1}_{\mathrm{orb}}\otimes\frac{\sigma_\alpha}{2}\right)
P_\ell(\mathbf{k})
|\psi_{n\mathbf{k}}\rangle .
\end{aligned}
\label{eq:layer_spin_projector}
\end{equation}
Here \(|\phi_{a\mathbf{k}}\rangle\) are the Bloch sums of the spinful
Wannier orbitals assigned to plane \(\ell\), and
\(|\psi_{n\mathbf{k}}\rangle\) is an eigenstate of the full slab.
We use the on-site Pauli approximation for the spin operator.
The projected expectation retains the weight of the state on the
plane, so that a state contributes in proportion to its weight there.
The group velocity in Eq.~\eqref{eq:layer_linear_edelstein} is that of
the same full-slab eigenstate. We obtain the surface responses by
summing \(\chi_{\alpha j}^{(\ell)}\) over the outermost four atomic
planes on each side and the full-slab response by summing over all
planes.

Fig.~\ref{fig:surface_edelstein}(a) compares the signed surface and
full-slab contributions to $\chi_{zy}$. The pronounced peak near
$\mu-E_F=0.73~\mathrm{eV}$ coincides with the energy highlighted in
Fig.~\ref{fig:bs}, where the chemical-potential cut intersects the
surface bands in the region of strongest spin splitting. The
bottom-surface susceptibility reaches
$\chi_{zy}^{\mathrm{surf}}/(e\tau)
=1.66\times10^{7}~\mathrm{m}^{-1}$, corresponding to
$2.52\times10^{-2}~\hbar/(\mathrm{V}\,\mathrm{\AA})$
for $\tau=10~\mathrm{fs}$. Averaged over the four-plane surface
region of thickness $4.80~\mathrm{\AA}$, this yields
$5.26\times10^{-3}~\hbar/(\mathrm{V}\,\mathrm{\AA}^{2})$,
approximately $36\%$ of the reported bulk CeNiAsO~\cite{chakraborty2025highly} benchmark
rescaled to the same relaxation time. This constitutes a substantial
response despite its confinement to a subnanometer surface region.
Near this chemical potential, the top- and bottom-surface contributions
reinforce each other and together account for approximately $87\%$
of the full-slab response, demonstrating its predominantly surface
character, consistent with our symmetry analysis.

Fig.~\ref{fig:surface_edelstein}(b) shows that the response remains
concentrated near the surfaces when the layer-resolved magnitudes
\(\lvert\chi_{zy}^{(\ell)}\rvert\) are averaged over
\(0.65\leq(\mu-E_F)/\mathrm{eV}\leq0.80\) and summed within each unit
cell. The bottom, top, and central cells yield \(7.66\), \(5.06\), and
\(0.78\), respectively, in units of \(10^6\,e\tau\,\mathrm{m}^{-1}\).
The inset shows the angular dependence of the bottom-surface spin
accumulation at \(\mu-E_F=0.73~\mathrm{eV}\). For an in-plane field of
magnitude \(E\) at an angle \(\theta\) from \(+x\), the nonrelativistic
selection rule gives \(\delta S_z=E\chi_{zy}\sin\theta\). The response
vanishes for a field along \(x\) and reverses sign between fields
along \(+y\) and \(-y\). The dipolar angular dependence of the accumulated spin therefore inherits the $p$-wave symmetry of the surface states, making it a fingerprint of the $p$-wave magnetism. The accumulated out-of-plane spin is accessible to polar magneto-optical Kerr microscopy ~\cite{Kato2004,Stamm2017}, which has been used to measure the relativistic Edelstein effect~\cite{sih_spatial_2005}.

{\it Conclusion.---} 

In this work, we establish a route to odd-parity-wave magnetism
at the surfaces of conventional coplanar antiferromagnets.
Combining first-principles calculations with spin space group
analysis of coplanar Mn$_5$Si$_3$, we demonstrate that
surface-induced symmetry breaking enables pronounced
nonrelativistic $p$-wave spin splitting of the surface bands and
Fermi surface, with a momentum-space spin texture compatible
with time-reversal symmetry. The resulting symmetry-allowed
linear Edelstein response is predominantly localized near the
surface.

The calculated Edelstein susceptibility $\chi_{zy}/\tau \sim 10^{7}~e\text{/m}$ is on par with experimental figures in established relativistic systems, such as WS$_2$/graphene heterostructures ($\chi/\tau \sim 10^{6}~e\text{/m}$)~\cite{10.1021/acs.nanolett.9b01611} or 2D heavy-metal surface alloys, like Bi/Ag(111) ($\chi/\tau \sim 10^{8}~e\text{/m}$)~\cite{PhysRevLett.98.186807, PhysRevLett.117.116602}. At a common relaxation time, its peak surface Edelstein susceptibility reaches approximately $36\%$ of the reported bulk response in the $p$-wave magnet CeNiAsO~\cite{chakraborty2025highly}.
 
Our work establishes surfaces of noncollinear antiferromagnets as promising platforms for nonrelativistic odd-parity-wave spin splitting and spin--charge conversion without relying on heavy elements with strong spin--orbit coupling, guided by spin group theory and illustrated explicitly for Mn$_5$Si$_3$. 

{\it Acknowledgment.---}

This work was supported by the European Research Council (ERC) through
Starting Grant No.~101165122 and Advanced Grant No.~101095925,
by the U.S. Department of Energy, Office of Science, under Award
No.~DE-SC0026038, and by the Deutsche Forschungsgemeinschaft
(DFG, German Research Foundation) through TRR~173
(Project No.~268565370, subprojects A03 and B13) and TRR~288
(Project No.~422213477, subprojects A09 and B05).
J.M.\ acknowledges additional support from the DFG through the
W\"urzburg-Dresden Cluster of Excellence \textit{ctd.qmat}
(EXC~2147, Project No.~390858490) and the Emmy Noether Programme
(Project No.~568440758).

\noindent


\bibliographystyle{apsrev4-2} 
\bibliography{refs}     

\end{document}